\documentclass{article}

\usepackage{arxiv}

\usepackage[utf8]{inputenc}
\usepackage[T1]{fontenc}
\usepackage{amsmath,amssymb}
\usepackage{graphicx}
\usepackage{array}
\usepackage{booktabs}
\usepackage{tabularx}
\usepackage{changepage}   %
\usepackage{microtype}
\usepackage[numbers,sort&compress]{natbib}
\usepackage[colorlinks=true,linkcolor=blue,citecolor=blue,urlcolor=blue]{hyperref}
\usepackage{url}
\usepackage{doi}

\newcommand{\extralength}{0cm}        %
\newcommand{\fulllength}{\textwidth}  %
\newcommand{\backmatteritem}[2]{\par\addvspace{6pt}\noindent\textbf{#1}\ #2\par}
\newcommand{\supplementary}[1]{\backmatteritem{Supplementary Materials:}{#1}}
\newcommand{\authorcontributions}[1]{\backmatteritem{Author Contributions:}{#1}}
\newcommand{\funding}[1]{\backmatteritem{Funding:}{#1}}
\newcommand{\institutionalreview}[1]{\backmatteritem{Institutional Review Board Statement:}{#1}}
\newcommand{\informedconsent}[1]{\backmatteritem{Informed Consent Statement:}{#1}}
\newcommand{\dataavailability}[1]{\backmatteritem{Data Availability Statement:}{#1}}
\newcommand{\acknowledgments}[1]{\backmatteritem{Acknowledgments:}{#1}}
\newcommand{\conflictsofinterest}[1]{\backmatteritem{Conflicts of Interest:}{#1}}
\newcommand{\abbreviations}[2]{\section*{#1}#2}
\newcommand{\ARUSsupplementarylead}{The following supporting information accompanies this article:}   %

\makeatletter
\renewcommand{\fnum@figure}{\textbf{\figurename~\thefigure}}
\renewcommand{\fnum@table}{\textbf{\tablename~\thetable}}
\makeatother

\newcommand{\ARUSabstract}{%
Transthoracic echocardiography requires finding acoustic windows between the ribs and lungs, a skill that is difficult to learn. We present ARUS, a simulator that renders B-mode images of a beating heart from patient computed tomography (CT) at interactive frame rates for arbitrary probe poses. Thin cardiac walls are reconstructed from the CT, valve leaflets are added as geometric models, and cardiac motion is transferred from a statistical heart model. Millions of moving point scatterers are summed coherently on a graphics processing unit using depth-dependent broadband point-spread functions, and attenuation through ribs and lungs is computed along each acoustic path, so that speckle and acoustic shadows change with the probe position. Against element-level SIMUS simulations in a homogeneous medium, the root-mean-square difference in the myocardial depth profiles was 0.68~dB, and the contrast of an anechoic cyst agreed within 2.4~dB. The complete simulation ran at about 46 frames per second on an NVIDIA RTX 5090. In a library of 64 dynamic models built from CT studies, automatically computed standard views passed anatomical checks in 86--100\% of the cases. ARUS provides images with known probe poses and anatomical labels for operator training and for the development of probe-guidance algorithms.%
}

\newcommand{\ARUSkeywords}{%
cardiac motion, coherent scattering, computed tomography, echocardiography, graphics processing units, point-spread function, synthetic data, ultrasound simulation %
}

\title{ARUS: A Real-Time Ultrasound Simulator}

\date{}

\renewcommand{\headeright}{Preprint}
\renewcommand{\undertitle}{Preprint}
\renewcommand{\shorttitle}{ARUS: A Real-Time Ultrasound Simulator}

\usepackage{authblk}

\newbox{\orcid}\sbox{\orcid}{\includegraphics[scale=0.06]{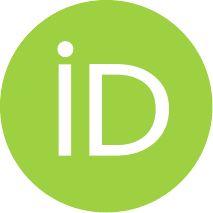}}
\newcommand{\orcidicon}[1]{\href{https://orcid.org/#1}{\usebox{\orcid}}\nobreak\hspace{1mm}}

\author[1]{\orcidicon{0009-0003-1309-5328}Cindy~M.~Solano-Cordero}
\author[1,2]{\orcidicon{0000-0002-9978-7012}Nerea~Encina-Baranda}
\author[3]{\orcidicon{0000-0002-4985-247X}Mailyn~P\'erez-Liva}
\author[1,2]{Robert~J.~Paneque-Yunta}
\author[1]{Fernando~Arias-Valcayo}
\author[1]{Sara~Gait\'an-Dom\'inguez}
\author[1,2]{Javier~G.~Mu\~noz}
\author[1,2]{Alejandro~Ariza-Carrasco}
\author[1]{Pablo~Mart\'inez-Mart\'inez}
\author[1,2]{Jos\'e~M.~Ud\'ias}
\author[1,2]{\orcidicon{0000-0001-7208-8863}Joaquin~L.~Herraiz\thanks{Corresponding author: \texttt{jlopezhe@ucm.es}}}
\affil[1]{Nuclear Physics Group and IPARCOS, Faculty of Physical Sciences, Complutense University of Madrid, 28040 Madrid, Spain}
\affil[2]{Health Research Institute of the Hospital Cl\'inico San Carlos (IdISSC), 28040 Madrid, Spain}
\affil[3]{Instituto de Tecnolog\'ias F\'isicas y de la Informaci\'on ``Leonardo Torres Quevedo'' (ITEFI), Spanish National Research Council (CSIC), 28006 Madrid, Spain}

\hypersetup{
pdftitle={ARUS: A Real-Time Ultrasound Simulator},
pdfauthor={Cindy M. Solano-Cordero, Nerea Encina-Baranda, Mailyn P\'erez-Liva, Robert J. Paneque-Yunta, Fernando Arias-Valcayo, Sara Gait\'an-Dom\'inguez, Javier G. Mu\~noz, Alejandro Ariza-Carrasco, Pablo Mart\'inez-Mart\'inez, Jos\'e M. Ud\'ias, Joaquin L. Herraiz},
}

\begin{document}
\maketitle
\begingroup\renewcommand{\thefootnote}{}\footnotetext{This work has been submitted to the IEEE for possible publication. Copyright may be transferred without notice, after which this version may no longer be accessible.}\endgroup

\begin{abstract}
\ARUSabstract
\end{abstract}

\keywords{\ARUSkeywords}

\section{Introduction}
\label{sec:introduction}

Echocardiography is a first-line cardiac imaging test because it is portable, safe, and relatively inexpensive. Its practice requires operators to find acoustic windows between the ribs, adjust the probe position and orientation with millimeter- and degree-scale precision, and interpret speckle and artifacts in real time~\cite{Tenajas2023}. However, acquiring these skills requires long supervised practice across diverse anatomies, while training on patients or volunteers offers limited opportunities for controlled repetition and standardized assessment of progress. Simulation-based training has therefore become an established complement to clinical teaching~\cite{Nayahangan2021,Dietrich2023,SolanoCordero2025}.

Several groups have developed systems that suggest how an operator should move the probe~\cite{Milletari2019,Droste2020}. In echocardiography, novices using artificial intelligence (AI) guidance have acquired images of diagnostic quality~\cite{Narang2021}. To train or evaluate a guidance system, including one for robotic scanning~\cite{Ao2025}, it is useful to know the probe pose (position and orientation) and the anatomy in the imaging plane. Such data are costly to acquire: sampling probe poses around a single parasternal view can take up to 20~min per participant~\cite{Milletari2019}, and poses measured with inertial or optical trackers are subject to measurement noise. Simulation can instead provide large numbers of synthetic images with precisely known probe poses and anatomical labels across diverse virtual patients~\cite{Gilbert2021,Amadou2024}.

When the probe moves behind a rib, part of the heart should fall into shadow. Within a clear window, speckle should change as the heart contracts or the imaging plane moves. A simulator for freehand scanning must update both effects while the operator moves the probe.

Table~\ref{tab:families} compares how existing methods handle scattering and propagation. Full-wave solvers reproduce diffraction, aberration, and reverberation at a cost of minutes to hours per image~\cite{Pinton2009,Treeby2010,Treeby2012}. Linear element-level simulators such as Field~II and SIMUS compute realistic speckle from point scatterers and serve as references for system design~\cite{Jensen1992,Jensen1996,Garcia2022,Garcia2024}. At the scatterer counts of a cardiac scene, they are too slow for interactive use. Convolution models express the image as a coherent sum of scatterers weighted by a point-spread function (PSF)~\cite{Bamber1980,Gao2009,Hergum2009}. Implemented on graphics processing units (GPUs) with the scatterer trajectories held in memory, they simulate dynamic cardiac sequences~\cite{Marion2009,Storve2015,Storve2017}, but typically assume a homogeneous propagation medium. Ray-based simulators driven by computed tomography (CT) or surface models reproduce reflection, refraction, and acoustic shadowing at interactive rates~\cite{Shams2008,Kutter2009,Velikova2023}. Hybrid methods combine ray tracing with PSF-weighted scatterers~\cite{Burger2013,Salehi2015,Mattausch2018,Wang2020}, and recent full-path ray-tracing methods add phase-aware scattering at seconds per image~\cite{Duelmer2025,Duelmer2025b}. Interpolative simulators resample recorded ultrasound volumes and are widely used in training. Their anatomical diversity is limited to the available recordings~\cite{SolanoCordero2025}. Generative models produce visually convincing images, sometimes conditioned on anatomical label maps~\cite{Tiago2022,Reynaud2023,Stojanovski2023}, but do not generally provide explicit physical control of probe pose and image acquisition.

Cardiac simulation adds the challenge of a dynamically deforming anatomy. Alessandrini et al.~\cite{Alessandrini2015,Alessandrini2018} combined electromechanical heart models with scatterers whose echogenicity was sampled from clinical recordings, producing synthetic sequences with ground-truth myocardial motion. Related pipelines generated paired three-dimensional ultrasound and magnetic resonance sequences of the same virtual patients~\cite{Zhou2018} and a large open database of synthetic echocardiographic recordings driven by a lumped-parameter model of cardiac mechanics and hemodynamics~\cite{Burman2024}. In these works, the surrounding structures and image artifacts come from clinical template recordings, and probe positions are limited to a few predefined apical views.

Amadou et al.~\cite{Amadou2024} combined GPU-based Monte Carlo path tracing, accounting for reflection and refraction, with point-scatterer convolution in CT segmentations of 1019 patients, including the ribs, sternum, and lungs. Standard views were located from anatomical landmarks, and images at arbitrary transthoracic probe poses were simulated in about 0.3~s per image and used to train a view classifier, but cardiac motion was not addressed. CT-based pipelines have also been proposed to generate view-controllable synthetic echocardiographic images with aligned anatomical labels~\cite{Perra2026} and to train navigation policies among standard views~\cite{Gong2026}. To our knowledge, no existing simulator combines coherent speckle formation in a dynamically deforming heart, patient-specific thoracic propagation, and interactive imaging at arbitrary transthoracic probe poses.

We present ARUS (a real-time ultrasound simulator), which combines patient-specific CT-derived anatomy, statistically generated cardiac motion, and thoracic acoustic propagation. ARUS belongs to the hybrid family of simulators in Table~\ref{tab:families}. Speckle arises from the coherent summation of persistent point scatterers that move with a beating heart, and CT-dependent propagation losses are evaluated along straight acoustic paths through the thorax of the patient.

We built 64 dynamic models from contrast-enhanced CT studies~\cite{Gonzalez2020,GonzalezDataPort2019} and computed probe poses for nine standard transthoracic views recommended by the American Society of Echocardiography (ASE)~\cite{Mitchell2019}. An interactive application lets the user move the probe on the skin and exports images with their probe poses and anatomical labels. We compared the image formation with element-level SIMUS, measured how lung and bone affected the image at a fixed pose, and timed the complete renderer. We assessed the standard views using anatomical checks on the simulated imaging planes. A detailed validation against clinical echocardiographic recordings is outside the scope of this study.

\begin{table}[htbp]
\begin{adjustwidth}{-\extralength}{0cm}
\caption{Main families of B-mode ultrasound simulators (based on~\cite{SolanoCordero2025}) and position of ARUS. PSF: point-spread function. Interpolative simulators, which resample recorded ultrasound volumes, are omitted because they do not model image formation.\label{tab:families}}
\small
\begin{tabularx}{\fulllength}{>{\raggedright\arraybackslash}p{3.3cm}>{\raggedright\arraybackslash}p{3.3cm}>{\raggedright\arraybackslash}X>{\raggedright\arraybackslash}X>{\raggedright\arraybackslash}p{3.3cm}}
\toprule
\textbf{Family} & \textbf{Examples} & \textbf{Origin of the speckle} & \textbf{Propagation effects} & \textbf{Speed}\\
\midrule
Full wave & \cite{Pinton2009,Treeby2010,Treeby2012} & Wave interference & Diffraction, aberration, reverberation & Minutes to hours per image\\
Linear, element level & Field~II~\cite{Jensen1996}, SIMUS~\cite{Garcia2022} & Element signals from point scatterers & Homogeneous medium & Offline for large numbers of scatterers\\
Convolution with a PSF & \cite{Gao2009,Hergum2009,Storve2017} & Coherent sum of PSF-weighted scatterers & Usually homogeneous & Fast, interactive on GPU~\cite{Storve2017}\\
Ray based & \cite{Shams2008,Kutter2009,Duelmer2025} & Texture or path-traced scattering & Reflection, refraction, shadowing & Interactive to seconds per image\\
Hybrid (rays and convolution) & \cite{Burger2013,Salehi2015,Mattausch2018,Amadou2024} & PSF-weighted scatterers & Reflection, refraction, shadowing & Interactive to about 0.3~s per image~\cite{Amadou2024}\\
Generative AI & \cite{Tiago2022,Reynaud2023,Stojanovski2023} & Learned appearance & Not explicit & Depends on the model\\
\midrule
ARUS (this work, hybrid) &  & Coherent sum of persistent scatterers with a precomputed complex PSF & CT path loss along straight rays and cortical echoes, without refraction or reverberation & Real time (45--47 frames per second on an RTX 5090)\\
\bottomrule
\end{tabularx}
\end{adjustwidth}
\end{table}

\section{Materials and Methods}
\label{sec:methods}

\subsection{Overview}
\label{sec:overview}

\begin{figure*}[!t]
\centering
\includegraphics[width=0.78\textwidth]{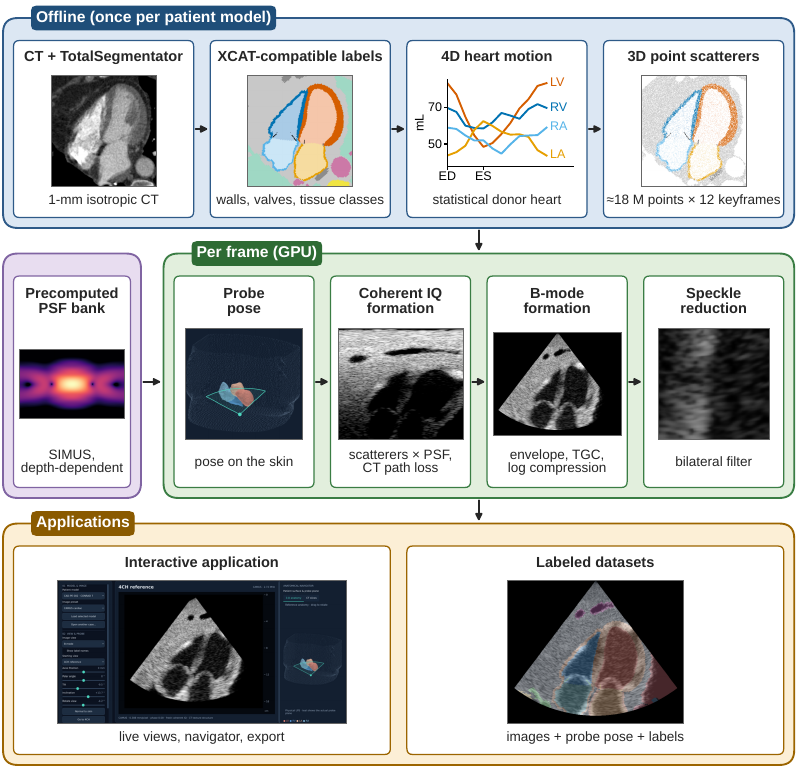}
\caption{Architecture of ARUS. Offline (top row), once per patient model, a contrast-enhanced CT is segmented and converted into XCAT-compatible tissue labels with reconstructed cardiac walls, valves, and acoustic materials. The motion of a heart sampled from the CONRAD statistical model is transferred to the patient-specific anatomy, and point-scatterer trajectories are generated over 12 stored keyframes. The reference complex PSF bank is precomputed with SIMUS. For every frame (middle row), the GPU-resident scatterers are transformed into the coordinate system of the current probe pose (a 3D position and orientation) and coherently summed using the PSF bank, accounting for CT-dependent path losses and cortical bone echoes, and the resulting IQ image is converted into a B-mode image. The same engine drives the interactive application and the production of labeled datasets (bottom row).}
\label{fig:pipeline}
\end{figure*}

We build each patient model once from CT (Figure~\ref{fig:pipeline}), including the thoracic tissue labels, the cardiac deformation field, and the scatterer trajectories. We compute the complex PSFs separately for each probe and acquisition setting. Before scanning, we load the patient model, the bone-surface samples, and the PSFs into GPU memory. For each frame, scatterer positions at the current cardiac phase are expressed in the coordinate system of the probe, and their acoustic contributions are weighted by the path-dependent transmission factors and coherently summed on a polar grid to form a complex baseband image (IQ). Envelope detection, time-gain compensation (TGC), logarithmic compression, scan conversion, and speckle-reduction filtering then produce the displayed B-mode image. No precomputed ultrasound image texture is warped at run time.

\subsection{Patient Models From CT}
\label{sec:anatomy}

The source anatomies were obtained from the public CAD-PE challenge dataset, which contains 91 contrast-enhanced CT pulmonary angiography studies~\cite{Gonzalez2020,GonzalezDataPort2019} (in-plane pixel size of 0.58--0.85~mm, slice thickness of 0.75--1.5~mm), in which the contrast agent delineates the four cardiac chambers. Each study is segmented at its native resolution with TotalSegmentator~\cite{Wasserthal2023} (version~2.11.0, tasks \texttt{total} and \texttt{heartchambers\_highres}). The CT and the label maps are then resampled to 1-mm isotropic voxels with linear and nearest-neighbor interpolation, respectively, and each class is mapped by name to a tissue class of the XCAT phantom~\cite{Segars2010} (Supplementary Tables~S1 and~S2). Unlabeled voxels inside the body are assigned to generic soft tissue, and a 2-mm skin layer is added. 

\begin{figure*}[!t]
\centering
\includegraphics[width=0.66\textwidth]{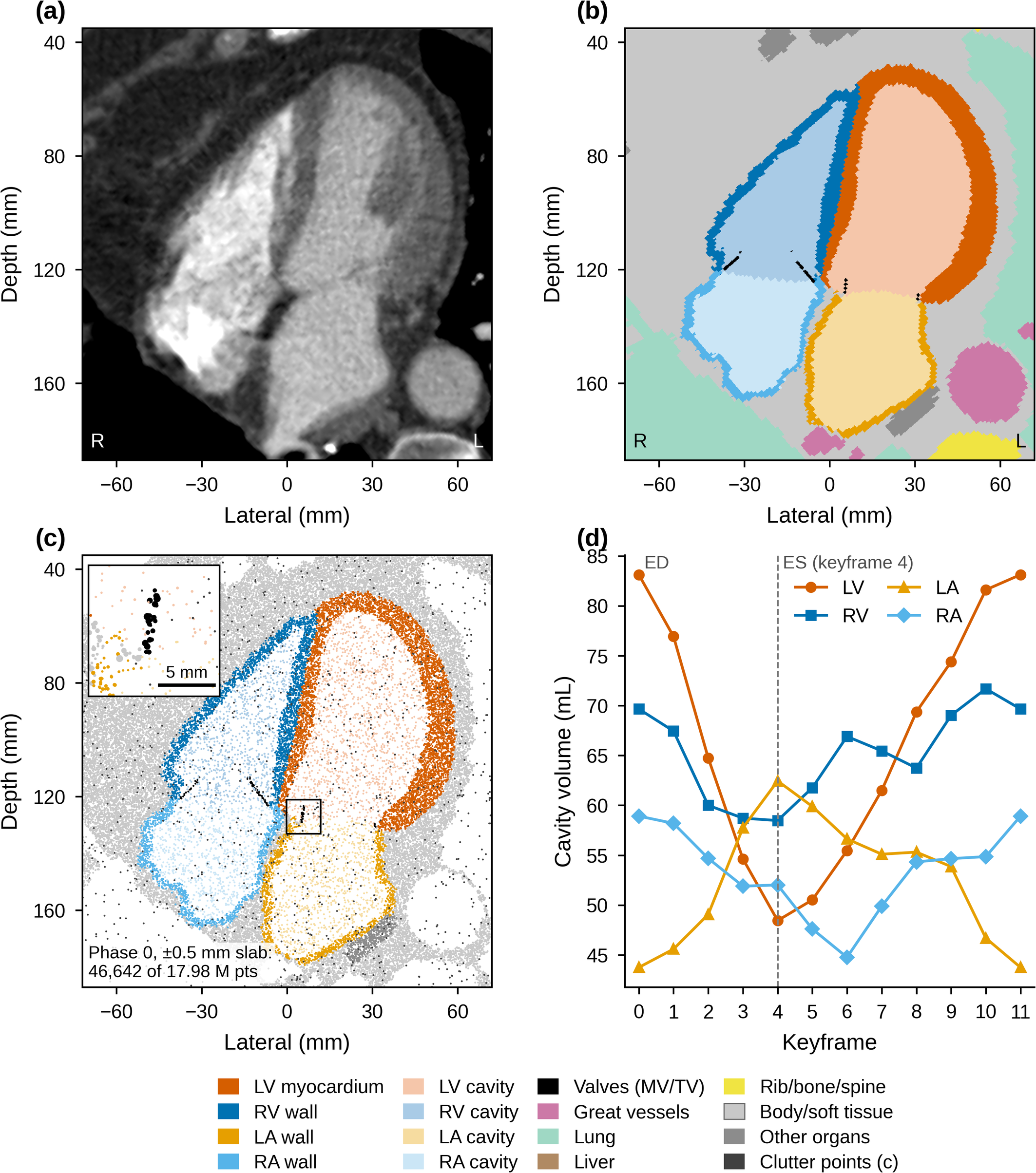}
\caption{Patient model built from CAD-PE study 002, shown in the apical four-chamber plane. (a)~Contrast-enhanced CT. (b)~Tissue labels, including the reconstructed RV and atrial walls and the valve leaflets. (c)~Point scatterers within $\pm$0.5~mm of the plane, colored by tissue class. The inset shows individual scatterers near the mitral annulus, with marker size proportional to the scattering amplitude. (d)~Simulated cavity volumes over the 12 stored keyframes, the last of which repeats the first to close the cardiac cycle. The minimum LV volume (end-systole, ES) occurs at keyframe 4. The simulated LV and RV ejection fractions, relative to the volume at the reference keyframe, are 41.7\% and 16\%, respectively. ED: end-diastole.}
\label{fig:anatomy}
\end{figure*}

The automatic segmentation includes an explicit label for the left-ventricular (LV) myocardium, but provides incomplete coverage of the thin free wall of the right ventricle (RV) and the walls of the left and right atria (LA, RA) (Section~\ref{sec:res_models}). We therefore reconstruct these walls from the CT. Along the outward normal at each free-wall point of the RV, LA, and RA cavities, the CT is sampled from $-5$ to $6$~mm in 0.5-mm steps and fitted with two blurred steps (Gaussian blur of 0.8~mm) between fixed blood, myocardium, and background levels. We search candidate endocardial offsets from $-2$ to $1.5$~mm and wall thicknesses from 1.5 to 5~mm in the RV and from 0.8 to 3.5~mm in the atria, in 0.25-mm steps. These bounds were set empirically. The objective combines a Huber data term with quadratic penalties for departures from zero offset and from the XCAT wall thickness. Each fitted parameter is averaged over the 12 nearest surface points. Geometric models of the valve leaflets are then added: each annulus is fitted as a plane with a smoothed outline to the interface between the two blood pools that the valve separates, and the leaflets are parametric surfaces attached to it, two for the mitral valve and three for the others, with nominal thicknesses of 0.9, 0.7, 0.5, and 0.4~mm for the mitral, tricuspid, aortic, and pulmonary valves. Each leaflet rotates about its attachment by an opening fraction prescribed as a function of the cardiac phase and synchronized with the time of minimum LV volume of the donor heart (Section~\ref{sec:motion}), while the annulus follows the cardiac deformation. Tissues are represented using fractional voxel occupancies, so that reconstructed structures thinner than the voxel size are preserved (Figure~\ref{fig:anatomy}).

Each of the 125 tissue classes is assigned the mass density, sound speed, and frequency-dependent attenuation parameters of the closest tissue in the IT'IS database of tissue properties, version~4.1~\cite{ITIS2022} (e.g., valve leaflets use the properties of the blood-vessel wall, see Supplementary Table~S1). In addition, each class is assigned a relative diffuse echogenicity, a prior value based partly on how similar the tissues are (e.g., 0.8 for myocardium and 1.2 for valve leaflets, relative to liver). This echogenicity scales the root-mean-square (RMS) amplitude of the point scatterers (Section~\ref{sec:scatterers}) and is a phenomenological parameter, not a calibrated acoustic backscatter coefficient. The acoustic properties are used to model additional propagation losses through bone and lung (Section~\ref{sec:propagation}), while the remaining tissues are treated as a homogeneous propagation background.

\subsection{Cardiac Motion}
\label{sec:motion}

A static CT provides a single cardiac phase, so the motion must come from a dynamic source. We use the CONRAD four-dimensional (4D) statistical shape model of the heart~\cite{Unberath2015}, built from 20 ten-phase cardiac CT angiographies, in which 16 principal-component coefficients define a complete heart over the cycle. The LV ejection fraction (EF) of its training subjects ranges from 29\% to 66\%. The 37 heart models of the XCAT library~\cite{Segars2010,Segars2013} were also examined, but, after Procrustes alignment, their LV shapes, radial contraction, and longitudinal shortening showed no appreciable variability, consistent with their construction from a common template.

For each model, a donor heart is randomly sampled from the CONRAD model. The reconstructed CT-derived anatomy defines the reference configuration of the patient model, while cardiac motion is obtained from the donor. If $T_A$ is the deformation of a donor chamber and $C$ maps the corresponding patient chamber onto it, the patient motion is $T_B=C^{-1}\circ T_A\circ C$. For each chamber, $C$ is obtained on a 2-mm grid by aligning the donor to the patient with a similarity transform computed from the centroids of the four cavities and then registering the signed distance maps of the two cavities with diffeomorphic demons~\cite{Vercauteren2009}. The inverse $C^{-1}$ is computed by iterative numerical inversion, and $T_A$ by the same registration between the donor cavity at each phase and at end-diastole. The four chamber fields are blended, with weights that decay exponentially (8-mm length) with the distance to each cavity, into a smooth field that vanishes 20~mm beyond the bounding box of the heart, and displacements are integrated from stationary velocity fields~\cite{Arsigny2006,Vercauteren2009}. Transferred directly, this motion reduces the myocardial volume by 24--28\% over the cycle (Section~\ref{sec:res_models}). To limit this loss, we refine the velocity field of each of the nine donor phases after end-diastole on a 5-mm control grid, within 15~mm of the heart, with 320 iterations of the Adam optimizer~\cite{Kingma2015}, by minimizing the squared logarithmic error of the cavity volumes with respect to the donor together with penalties on myocardial volume change, folding, and roughness. The refined fields are interpolated in time with a periodic cubic spline to obtain the 12 keyframes.

A model is accepted only if, at every keyframe, the total myocardial volume deviates from its reference value by at most 5\% and the volume of each of the four cavities, normalized to its reference volume, differs from the corresponding donor ratio by at most 5 percentage points. In addition, the Jacobian determinant of the deformation must be at least 0.1, no element may be inverted, and the cycle must close exactly. These criteria check the geometry and whether each cavity volume follows that of the donor within the stated tolerances. Each model stores 12 keyframes 80~ms apart over a 0.88-s cycle, the last repeating the first. Because the CAD-PE studies are not gated to the electrocardiogram (ECG), their cardiac phase is unknown, and the CT-derived anatomy is treated as the end-diastolic (ED) reference configuration by convention.

\subsection{Persistent Scatterers}
\label{sec:scatterers}

Diffuse scattering is represented by point scatterers sampled once, in the reference anatomy, as a homogeneous Poisson process with number density $n_s=4$~mm$^{-3}$ and continuous positions inside the voxels. The tissue class $m_i$ of each point is drawn from the fractional occupancy of its voxel, and the point receives a fixed signed amplitude
\begin{equation}
a_i\sim\mathcal{N}\!\left(0,\,\frac{r_{m_i}^2}{n_s}\right),
\label{eq:amplitude}
\end{equation}
where $r_m$ is the relative echogenicity of class $m$. With this normalization, the expected sum of squared scattering amplitudes per unit volume is $r_m^2$, independently of the sampling density. The chosen density is the lowest of four tested values (1--8~mm$^{-3}$) that yielded envelope statistics close to those of fully developed speckle in a phantom simulated with SIMUS, with an envelope signal-to-noise ratio of 1.84, compared with the theoretical Rayleigh value of 1.91~\cite{Wagner1983}. Stratified sampling schemes could reduce this number further~\cite{Gaits2024}.

The points are carried through the cycle by the deformation of each keyframe, which is inverted numerically to a tolerance of 0.001~mm. Each persistent tissue scatterer retains its assigned amplitude and moves with the local tissue deformation throughout the cardiac cycle, while leaflet scatterers remain attached to the valve meshes. Scatterers fill the bounding box of the heart enlarged by 45~mm, independently of the imaging plane. The rest of the thorax contributes only to the propagation (Section~\ref{sec:propagation}). In the CAD-PE 002 model, this region contains 17.4 million tissue and valve points.

Two multiplicative factors add tissue heterogeneity. A smooth log-normal factor in the myocardium introduces the regional variations of echogenicity seen in clinical images. It is obtained by smoothing white noise with a 5-mm Gaussian kernel, has a standard deviation of 9~dB, and preserves the myocardial energy. Both parameters were chosen by comparison with CAMUS training images~\cite{Leclerc2019}. A second factor, which we call CT texture, transfers the structure of the CT to the soft tissue around the heart. Hounsfield units (HU) are clipped to $[-180,150]$, smoothed with a 0.6-mm Gaussian kernel, and converted into mass density $\rho_{\mathrm{CT}}$~\cite{Schneider1996}. With $Z=\rho_{\mathrm{CT}}\,c_m$, the amplitude of each scatterer in soft tissue outside the heart is multiplied by
\begin{equation}
\tau_i=\frac{\rho_{\mathrm{CT}}}{\rho_m}\,N\,\min\!\left(\frac{\sqrt{0.25\,\sigma_{\ln Z}^2+\kappa^2}}{\kappa},\,4\right),
\label{eq:cttexture}
\end{equation}
where $c_m$ and $\rho_m$ are the tabulated sound speed and density of the tissue class, $\sigma_{\ln Z}$ is the local standard deviation of $\ln Z$ in a 1-mm neighborhood, $\kappa=0.015$, and $N$ is a constant per model (0.78 in the two benchmarked models) chosen so that the total energy of these scatterers equals that obtained with the density ratio alone.

Optional perturbations add an in-plane probe walk, occasional jumps, slow drift, and respiratory displacement. We also include faint clutter and redraw a fraction of the weak blood scatterers at each keyframe. We fitted these settings to temporal statistics from 40 EchoNet-Dynamic recordings~\cite{Ouyang2020} (Table~\ref{tab:parameters}). These perturbations are enabled by default and were active in the experiments of Figures~\ref{fig:window} and~\ref{fig:views} and Table~\ref{tab:performance}. The blood scatterers only emulate temporal speckle decorrelation. Blood flow is not modeled. Blood and clutter add about 0.5 million points, for a total of 17.98 million trajectories over 12 keyframes (2.41~GiB) in the representative model.

\subsection{Coherent Image Formation on the GPU}
\label{sec:formation}

Let $\mathbf{o}$ be the probe origin and $\mathbf{B}$ an orthonormal basis whose columns are the lateral, elevation, and axial directions. A scatterer at $\mathbf{p}_i(t)$ has probe coordinates $(x_i,y_i,z_i)^{\mathsf T}=\mathbf{B}^{\mathsf T}\left[\mathbf{p}_i(t)-\mathbf{o}\right]$, in-plane range $r_i=\sqrt{x_i^2+z_i^2}$, azimuth $\theta_i=\operatorname{atan2}(x_i,z_i)$, and path length $\ell_i=\sqrt{r_i^2+y_i^2}$. The complex image on the polar grid $(r_b,\theta_a)$ is the sum over the points within the elevation support $|y_i|\le 8$~mm,
\begin{equation}
s(r_b,\theta_a)=\sum_i a_i\,g_i\,w_e(r_i,|y_i|)\,e^{-\mathrm{j}k_0\ell_i}\,H\!\left(r_b-\ell_i,\,\theta_a-\theta_i,\,r_i\right),
\label{eq:iq}
\end{equation}
where $\mathrm{j}$ is the imaginary unit, $k_0=4\pi f_c/c$ is the two-way phase coefficient at the center frequency $f_c$ ($c=1540$~m/s), $g_i$ is the transmission factor of the acoustic path (Section~\ref{sec:propagation}), $w_e$ is the elevation sensitivity, and $H$ is the depth-dependent complex baseband PSF. Because the carrier phase is computed from the continuous path length, subvoxel changes in the acoustic path change the phase of each contribution, so that speckle evolves through coherent interference. About one million points fall within the elevation support in a typical view.

The functions $H$ and $w_e$ are precomputed with the 3D linear simulator SIMUS~\cite{Garcia2022,Garcia2024}, through its Python implementation~\cite{Garcia2021,Bernardino2024}. SIMUS agrees with other acoustic simulators in homogeneous media~\cite{Cigier2022} and is not required at run time. The reference acquisition is a 64-element P4-2v phased array at 2.72~MHz with an 80$^\circ$ diverging transmission and delay-and-sum (DAS) beamforming (Supplementary Table~S3). For point targets at depths of 10--170~mm in 5-mm steps and for five attenuation coefficients between 0 and 1~dB\,cm$^{-1}$\,MHz$^{-1}$, the bank stores the complex response within $\pm$1.5~mm in range and $\pm$20$^\circ$ in angle, together with the elevation sensitivity up to 8~mm from the image plane. It retains the sidelobes of the acquisition and the spectral downshift and pulse broadening caused by frequency-dependent attenuation. The on-axis response is rotated to other angles and the elevation response is treated as separable. Both approximations are quantified in Section~\ref{sec:res_simus}. Points shallower than 10~mm use the first node, and additional banks with 10-mm spacing extend the depth to 32~cm, beyond the 30-cm maximum of the application.

A diverging wave gives a broader lateral response than a focused beam. The default configuration therefore uses a second bank that approximates ideal dynamic focusing in transmission and reception: the spectrum of the reference bank is multiplied by the angular response of a transmit and a receive aperture (up to 19.15~mm wide, with a minimum F-number of 1) and by a Gaussian receive filter with a full width at half maximum (FWHM) of 4~MHz, preserving the energy of each node (Supplementary Section~S1). This bank does not model a particular commercial scanner.

The CUDA kernels are launched from Python through CuPy~\cite{Okuta2017}. The default polar grid of $1024\times 320$ samples covers depths of 0--160~mm and a sector of 74.6$^\circ$, the median sector of the CAMUS training images. The summation in Equation~(\ref{eq:iq}) dominates the computation time. A warp of 32 GPU threads cooperates on each scatterer, with adjacent threads updating neighboring angular cells, which promotes coalesced memory accesses and is mathematically equivalent to the direct summation.

\subsection{Patient-Specific Propagation}
\label{sec:propagation}

The PSF bank already includes the attenuation of a homogeneous soft tissue (0.5~dB\,cm$^{-1}$\,MHz$^{-1}$ by default). Lung, ribs, other bones, and the spine are modeled on top of it. For every scatterer selected in a frame, the straight segment from the probe to the point is traversed through the voxels of the labeled CT, and the transmission factor in Equation~(\ref{eq:iq}) is
\begin{equation}
g_i=\exp\!\left(-2\int_{\mathbf{o}}^{\mathbf{p}_i}\alpha_{\mathrm{ex}}(s)\,\mathrm{d}s\right)\,\prod_{k}\frac{4Z_kZ_{k+1}}{(Z_k+Z_{k+1})^2},
\label{eq:pathloss}
\end{equation}
where $\alpha_{\mathrm{ex}}\ge 0$ is the amplitude attenuation of these tissues at $f_c$, in nepers per unit length, in excess of the soft-tissue attenuation already included in the bank, and the factor of two accounts for the round trip. This additional attenuation is evaluated at the center frequency, without modeling its frequency-dependent effects on the PSF. The product runs over the interfaces of these tissues with their neighbors along the path. Each factor represents the round-trip pressure transmission across an interface under the normal-incidence approximation, where $Z=\rho c$ is the tabulated acoustic impedance. The total loss is limited to 120~dB. Because propagation losses are evaluated along the straight path from the probe to each selected scatterer, the resulting acoustic shadows depend on the probe contact point and orientation. Pham et al.~\cite{Pham2012} applied a related CT-based attenuation with focused beam tracing. All other tissues share a single sound speed and attenuation, so aberration by fat and enhancement behind blood are not reproduced.

Attenuation alone cannot produce the bright echo of a cortical surface. Bone surfaces are therefore sampled once at a spacing of 0.35~mm, and each sample $j$, with associated area $A_j$, acts as a coherent source of strength
\begin{equation}
q_j=A_j\,R_{p,j}\cos\psi_j\,\exp\!\left(-\frac{\psi_j^2}{2\sigma_\psi^2}\right),
\label{eq:cortical}
\end{equation}
where $R_{p,j}=(Z_2-Z_1)/(Z_2+Z_1)$ is the pressure reflection coefficient between bone ($Z_2$) and the adjacent tissue ($Z_1$), $\psi_j$ is the angle between the beam and the surface normal, and $\sigma_\psi=24^\circ$ is a fixed phenomenological angular width. Samples facing away from the probe are discarded. The acoustic contributions of the remaining surface samples are weighted by the corresponding path-dependent transmission factors and coherently added to the IQ image in Equation~(\ref{eq:iq}). Their amplitude scale is phenomenological. With the areas $A_j$ expressed in mm$^2$, the surface sources are added with unit weight relative to the tissue scatterers. Refraction and reverberation are not modeled.

\subsection{B-Mode Formation and Display}
\label{sec:display}

The envelope $e=|s|$ is compensated with a TGC applied for display only, $G(r)=\operatorname{clip}[\gamma(r-r_0),-L,L]$, where $\operatorname{clip}(x,a,b)$ limits $x$ to $[a,b]$, $\gamma=3$~dB/cm, $r_0=60$~mm, and $L=40$~dB. The compensated envelope is normalized by a reference amplitude $A_{\mathrm{ref}}$, defined once per model as the maximum compensated envelope amplitude across all keyframes at a reference pose (an apical four-chamber pose defined from the centroids of the LV, LA, and RV cavities), and compressed logarithmically:
\begin{equation}
B=\operatorname{clip}\!\left(\frac{10\log_{10}(\hat e^{\,2}+\varepsilon^2)+E+D}{D},\,0,\,1\right),
\label{eq:display}
\end{equation}
where $\hat e=e\,10^{G/20}/A_{\mathrm{ref}}$, $D$ is the dynamic range in decibels, $E$ is an additive exposure adjustment in decibels, and $\varepsilon$ is the normalized amplitude floor used in the logarithmic compression. The image is scan-converted to a Cartesian grid with a pixel spacing of 0.308~mm, selected based on the CAMUS images, smoothed slightly with a Gaussian kernel, and processed with a GPU-based bilateral filter~\cite{Tomasi1998} intended to approximate the speckle-reduction processing used in clinical scanners. The filter is controlled by its blending strength, spatial width, and range width, the latter defined relative to the 99th percentile of the image intensities. The display settings were selected by comparison with CAMUS training patients. They never modify the IQ data, and the anatomical labels play no role in the display processing. Table~\ref{tab:parameters} lists the default parameters.

\begin{table}[!t]
\caption{Default ARUS parameters. RMS: root mean square.\label{tab:parameters}}
\centering
\footnotesize
\begin{tabularx}{\columnwidth}{>{\raggedright\arraybackslash}p{2.75cm}>{\raggedright\arraybackslash}X}
\toprule
\textbf{Parameter} & \textbf{Default value}\\
\midrule
Probe / center frequency & P4-2v, 64 elements / 2.72~MHz\\
Complex PSF & Focused bank synthesized from the SIMUS bank (10--170~mm)\\
Soft tissue & 0.5~dB\,cm$^{-1}$\,MHz$^{-1}$, 1540~m/s\\
Scatterer density / elevation support & 4~mm$^{-3}$ / $\pm$8~mm\\
Myocardial heterogeneity & 9-dB standard deviation, 5-mm smoothing\\
Cardiac cycle & 12 keyframes, 80-ms intervals\\
Probe walk / jumps / drift / respiration & 1.25~mm RMS per keyframe / 3~mm RMS, probability 0.08 / 0.6~mm RMS over the cycle / 2.5~mm\\
Blood / clutter & 0.6~mm$^{-3}$, 30\% redrawn per keyframe / 0.05~mm$^{-3}$\\
Cortical echoes & 0.35-mm surface sampling, $\sigma_\psi=24^\circ$, unit weight per mm$^2$\\
Polar grid / sector / depth & $1024\times 320$ / 74.6$^\circ$ / 0--160~mm\\
TGC & 3~dB/cm, zero at 60~mm, limited to $\pm$40~dB\\
Dynamic range / exposure / floor & 45~dB / $+$8~dB / $-$55~dB\\
Pixel size / Gaussian smoothing & 0.308~mm / 0.25~mm\\
Bilateral strength / spatial / range width & 0.5 / 0.5~mm / 0.12\\
\bottomrule
\end{tabularx}
\end{table}

\subsection{Interactive Application and Standard Views}
\label{sec:application}

ARUS is operated through a PySide6 desktop application with a graphical user interface (GUI). It keeps the model resident on the GPU and processes only the most recent rendering request, which prevents the accumulation of outdated frames during rapid probe manipulation. The probe moves on the skin surface extracted from the CT, which fixes one of the six degrees of freedom of its pose. The other five are set with controls: the position along and around the body, and the tilt, inclination, and rotation of the probe relative to the skin. The depth (8--30~cm), sector width, steering, gain, and speckle realization are adjustable. Anatomical labels corresponding to the current imaging plane and cardiac phase can be overlaid on the image, and a navigator shows the imaging plane in the CT and in a 3D rendering of the anatomy.

The probe poses of nine standard transthoracic views recommended by the ASE~\cite{Mitchell2019} are computed automatically from anatomical landmarks for each model. The apical four-chamber (A4C) plane, for example, passes through the LV apex and the centers of the mitral and tricuspid annuli. The contact point is then chosen within this plane as the clearest acoustic window, that is, the stable skin contact that minimizes the fraction of rays that cross lung or bone before reaching the heart (with small penalties for deep or off-apex contacts). A contact is considered stable when displacing it by 2~mm along the body or by 2$^\circ$ around it moves its projection on the skin by at most 5~mm and changes the beam direction by at most 10$^\circ$. The parasternal long-axis (PLAX) and short-axis (PSAX) views and the apical two-, three-, and five-chamber (A2C, A3C, A5C) views are obtained analogously from view-specific anatomical landmarks. As a reference for the window search, a centroid-based preset defines the four-chamber plane from the centroids of the LV, LA, and RV cavities and places the probe at the nearest skin point in that plane, without optimizing the acoustic window.
A production mode saves, for every requested pose and cardiac phase, the image, the probe pose, and optionally the label map.

\subsection{Evaluation}
\label{sec:evaluation}

We compared ARUS with SIMUS simulations of identical scatterers, using the diverging-wave reference bank, homogeneous propagation, and envelopes without display processing. These tests used a cyst phantom, point targets, and six cardiac views of three verification models (CAD-PE 001, 002, and 005) at two cardiac phases. In these models, the scatterers were restricted to a slab of $\pm$8~mm around the image plane, and cardiac motion was transferred from the gated cardiac CT sample distributed with 3D Slicer~\cite{Fedorov2012}. These differences do not affect the comparison, because both simulators receive the same scatterers. In each view, the mean power of the myocardial envelope was computed in 10-mm depth bands, and the RMS difference between ARUS and SIMUS over the bands, in decibels, was averaged over the six views. The correlation between the myocardial envelopes of both simulators was computed pixel by pixel in each view and averaged in the same way. The cyst contrast was computed as $10\log_{10}$ of the ratio between the mean envelope power within 3~mm of the cyst center and in background regions at the same depth, 8--13~mm from the center. For point targets, we compared the response energy in a window around the target ($\pm$8~mm laterally and $\pm$1.2~mm in range) and the envelope shape, quantified as the relative $L_2$ difference between the peak-normalized envelopes in the same window. Lateral widths were measured at half the maximum of the lateral envelope profile ($-6$~dB). Because the reference PSF bank is derived from SIMUS, this comparison assesses the errors introduced by the image-domain approximations and is not an independent validation of the underlying acoustic model. The focused bank was compared separately with focused SIMUS acquisitions. The same view was also rendered with an intensity-based ray renderer, used as an incoherent baseline, that accumulates reflected intensities from a textured acoustic-impedance volume without coherent summation.

To measure the effect of patient-specific propagation, CT-dependent path losses and cortical echoes were switched on and off at the same probe pose, cardiac phase, scatterer realization, and display settings. To check the automatic views, we assessed the 64 library models. Each view was assessed on the end-diastolic label map of its image plane with fixed thresholds on the presence, absence, relative position, and circularity of the relevant structures (Supplementary Table~S4). The frame rate of the complete configuration was measured on a workstation with an NVIDIA RTX 5090 (32~GB, Intel i9-14900KF, CUDA 12.8, CuPy 14.1.1), with additional indicative measurements on an RTX 3090 (24~GB) shared with other computational jobs.

The GUI and the analysis scripts were developed with the assistance of a generative AI model (Claude, Anthropic), as stated in the Acknowledgments.

\section{Results}
\label{sec:results}

\subsection{Agreement With Element-Level Simulation}
\label{sec:res_simus}

\begin{figure*}[!t]
\centering
\includegraphics[width=0.80\textwidth]{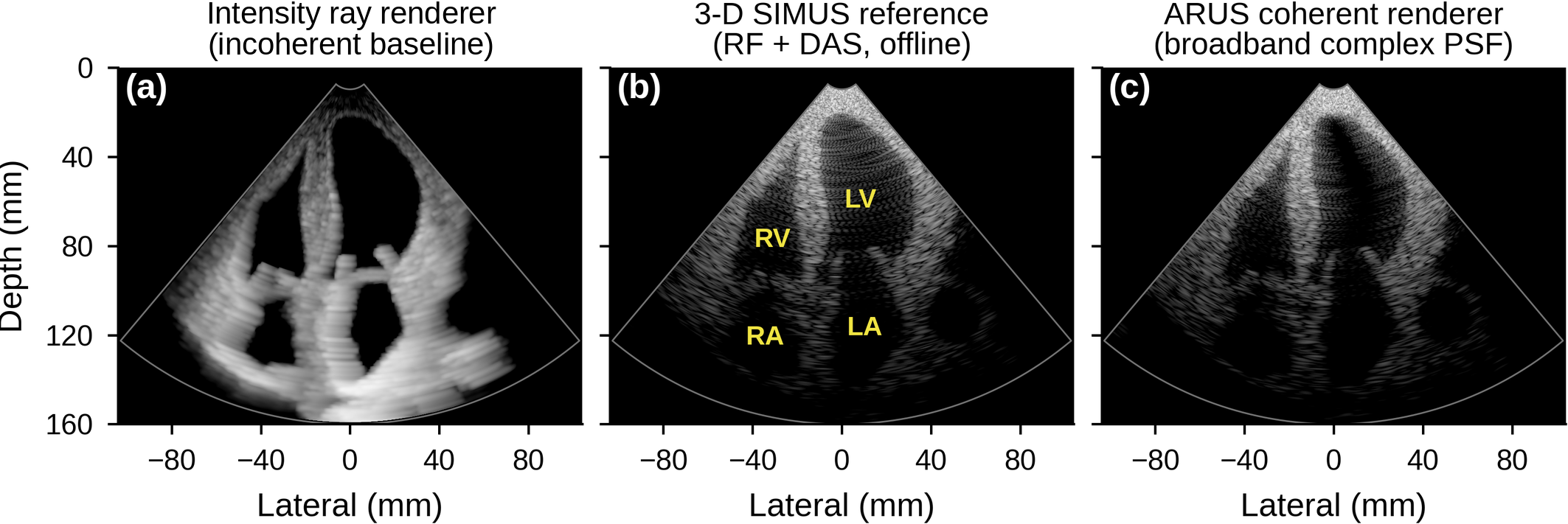}\\[3pt]
\includegraphics[width=0.80\textwidth]{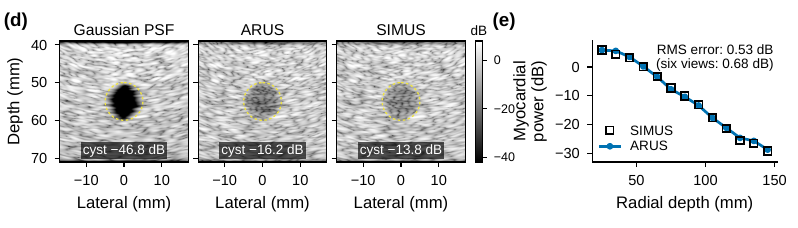}
\caption{ARUS compared with element-level SIMUS (P4-2v, 2.72~MHz, diverging-wave response, homogeneous propagation). (a)--(c)~The same verification-model apical view rendered by the intensity-based ray renderer without coherent summation, by SIMUS, and by ARUS (80$^\circ$ sector, 50-dB display range without TGC, which darkens the deep region). Panels (b) and (c) use identical scatterers and display scale. (d)~Phantom with 38,061 scatterers and an anechoic cyst, without attenuation, simulated with a Gaussian main-lobe PSF, with ARUS, and with SIMUS, with the gray scale in dB relative to the background mean. (e)~Myocardial envelope power versus depth for the view in (b) and (c), with 0~dB corresponding to SIMUS at 55~mm.}
\label{fig:simus}
\end{figure*}

Figure~\ref{fig:simus} compares ARUS with complete SIMUS simulations of the same scatterers, in which the radio-frequency (RF) signals of every element are computed and beamformed. ARUS reproduces the interference-based speckle texture and depth-dependent echo decay of the reference simulation, whereas the intensity-based renderer does not (Figure~\ref{fig:simus}a--c). Table~\ref{tab:verification} summarizes the quantitative agreement.

Including the sidelobe response was important for reproducing the cyst-to-background contrast obtained with SIMUS. For a cyst of 5-mm radius at a depth of 55~mm, the cyst-to-background contrast was $-16.2$~dB with ARUS and $-13.8$~dB with SIMUS, a difference of 2.4~dB. A separable Gaussian approximation of the main lobe, which lacks the sidelobes that fill anechoic regions, gave an unrealistically clean cyst at $-46.8$~dB, 33.0~dB away from SIMUS (Figure~\ref{fig:simus}d).

For point targets at depths between the nodes of the bank, in an attenuating medium, the response energy differed from SIMUS by 0.15~dB on average. The on-axis envelope shape agreed within 2.4\% on average. The largest error, 15.4\% at 22.5~mm, suggests that the 5-mm node spacing may be insufficient to capture the rapid variation of the PSF in the near field. Off axis, the rotation of the on-axis response raised the error to 16.5\% at 25$^\circ$ (without attenuation). Frequency-dependent attenuation was also essential: when the attenuation was applied only at the center frequency instead of to each spectral component, the loss of a point target at 140~mm was 38.1~dB, compared with 31.1~dB in SIMUS.

In the six cardiac views, the mean power of the myocardial envelope in 10-mm depth bands agreed with SIMUS with an RMS error of 0.68~dB, averaged over the views (Figure~\ref{fig:simus}e). The individual speckle patterns agreed less closely, with a mean correlation of 0.66 between the myocardial envelopes of both simulators. This is expected from the approximations of the off-axis and elevation responses: for points outside the image plane, the elevation sensitivity differed by up to 2.7~dB between nodes, and the echoes were displaced in range by 0.06--0.55~mm, up to one wavelength. Under the tested conditions, ARUS closely reproduces the depth-dependent myocardial echo profile of SIMUS, whereas the pixel-level speckle pattern is reproduced only approximately.

The focused bank reproduced the on-axis lateral width of focused SIMUS acquisitions within 2.3\% at 40, 80, and 120~mm when the transmit focus was placed at the depth of each target. At 25$^\circ$, the SIMUS beams were 15--21\% wider. With a single transmit focus at 70~mm, closer to clinical practice, the SIMUS beam was 48\% wider at 40~mm. The idealized focused bank produces a narrower near-field response than the single-transmit-focus SIMUS configuration considered here. For reference, SIMUS required 33--43~min for each pair of cardiac frames on a shared 10-core central processing unit (CPU, Intel Xeon W-2155), whereas ARUS forms each frame in tens of milliseconds.

\begin{table}[!t]
\caption{Agreement between ARUS and element-level SIMUS.\label{tab:verification}}
\centering
\footnotesize
\setlength{\tabcolsep}{4pt}
\begin{tabularx}{\columnwidth}{>{\raggedright\arraybackslash}X>{\raggedright\arraybackslash}p{2.9cm}}
\toprule
\textbf{Test and metric} & \textbf{ARUS vs.\ SIMUS}\\
\midrule
\multicolumn{2}{l}{\textit{Reference bank (diverging wave)}}\\
Anechoic cyst, contrast & $-16.2$ vs.\ $-13.8$~dB\\
Same cyst, Gaussian main-lobe PSF & $-46.8$ vs.\ $-13.8$~dB\\
Point targets between nodes, energy & 0.15-dB mean difference\\
On-axis envelope shape & Error 2.4\% mean, 15.4\% at 22.5~mm\\
Envelope shape at 25$^\circ$ & Error 16.5\%\\
Point target at 140~mm, attenuation at $f_c$ only & Loss 38.1 vs.\ 31.1~dB\\
Myocardial depth profile, six views & RMS error 0.68~dB\\
Myocardial envelope correlation & 0.66\\
Out-of-plane points: elevation sensitivity / range shift & Up to 2.7~dB / 0.06--0.55~mm\\
\midrule
\multicolumn{2}{l}{\textit{Focused bank}}\\
On-axis lateral width, focus at target depth & Within 2.3\% at 40, 80, 120~mm\\
Lateral width at 25$^\circ$, focus at target depth & SIMUS 15--21\% wider\\
Lateral width at 40~mm, single focus at 70~mm & SIMUS 48\% wider\\
\bottomrule
\end{tabularx}
\end{table}

\subsection{Patient Models and Motion Consistency}
\label{sec:res_models}

In the three verification studies (CAD-PE 001, 002, and 005), wall reconstruction raised the fraction of the cavity boundary covered by myocardium from about one quarter to 97.0--98.3\% in the RV, and from almost zero to 93.3--98.5\% in the LA and 89.0--97.3\% in the RA. These values measure how complete the walls are. They do not test the accuracy of their thickness.

Direct motion transfer reduced the myocardial volume by 24--28\% over the cardiac cycle. The regularized refinement removed most of this loss. In four refined models examined in detail, the myocardial volume changed by 0.22--0.43\%, and the LV EF (41--59\%) remained within 1.3 percentage points of the donor hearts.

Of the 91 CAD-PE studies, 59 (65\%) passed all the checks and form the library, which contains 64 dynamic models because two studies (CAD-PE 002 and 005) were paired with four and three donor hearts, respectively. Of the 32 studies rejected, 25 were due to the wall reconstruction or to a heart at the limit of the CT field of view, two to the lack of a stable unobstructed apical window, one to the deformation criteria, and four to other checks (self-crossing of the transported skin surface, the valve annulus fit, or the number of scatterers, see Supplementary Table~S5). The LV EFs of the library (40--70\%) are within 2.2 percentage points of those of their donor hearts. The donors are random draws from the statistical model, so their range differs from that of its training subjects (29--66\%). Passing these checks does not establish physiologically normal biventricular function: the model of Figure~\ref{fig:anatomy} has a simulated LV EF of 41.7\% and an RV EF of 16\%.

\subsection{Patient-Specific Acoustic Window}
\label{sec:res_window}

\begin{figure*}[!t]
\centering
\includegraphics[width=0.80\textwidth]{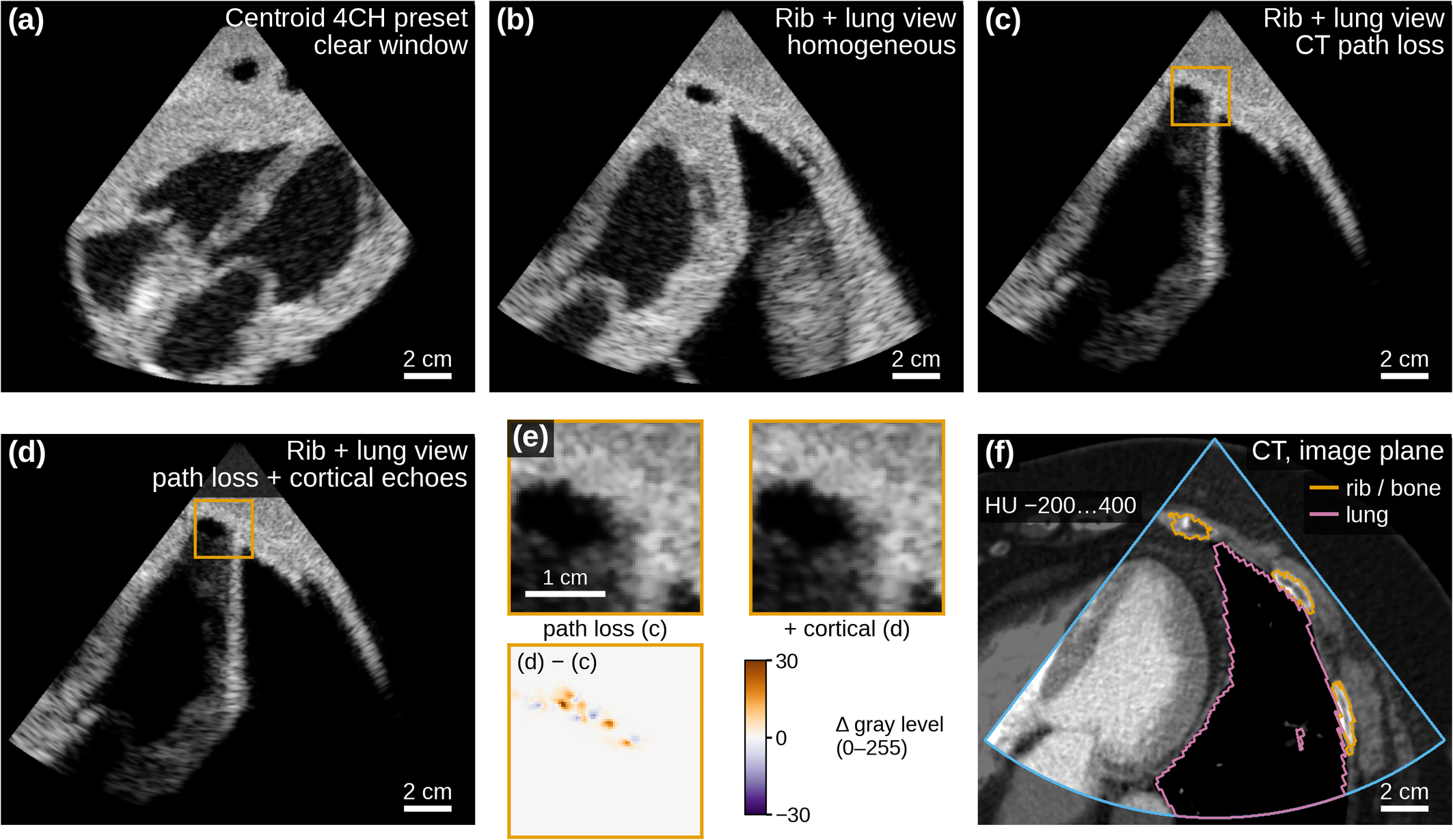}
\caption{Effect of the patient-specific propagation (end-diastole, fixed gain, identical scatterers). (a)~Centroid-based four-chamber preset through a clear acoustic window. (b)--(d)~Probe displaced 20~mm caudally and 40$^\circ$ around the chest, so that the beam crosses a rib and the lung margin: (b)~homogeneous propagation, (c)~CT path loss, which produces the shadow behind the rib, and (d)~CT path loss with cortical echoes. (e)~Close-ups of (c) and (d) at the rib surface, and their difference. (f)~CT resampled in the imaging plane, with the contours of the sector (blue), bone (orange), and lung (pink). The dark near-field discs are costal cartilages (labeled in Figure~\ref{fig:gui}b), a tissue class that has no diffuse scatterers in the model and is not included in the path loss or the cortical echoes.}
\label{fig:window}
\end{figure*}

At the displaced probe position in Figure~\ref{fig:window}, the beam crossed a rib and the lung margin. With homogeneous propagation, the heart remained visible through the rib. With the scatterers and gain fixed, enabling the CT path loss produced a shadow behind the rib and reduced the mean myocardial gray level from 142.5 to 60.5 on the 8-bit display scale (a 57.5\% reduction). With CT texture disabled, the path loss reduced the echo amplitude of the heart behind the bone by 23.6~dB. The cortical echoes added a bright, localized rib surface (a maximum increase of 29 and 32 gray levels in CAD-PE 002 and 005, respectively) while preserving the shadow. In unobstructed views, the CT-dependent propagation changed the mean myocardial intensity by less than 0.1 gray levels.

The CT labels also improve the placement of the standard views. In nine of ten CT studies examined (CAD-PE 002, 004 to 008, and 011 to 013), the centroid-based preset left up to 49\% of the rays directed toward the heart crossing lung or bone, and the window-aware search reduced this fraction to 0\%. In the remaining study (CAD-PE 009), all these rays were obstructed with the preset, and the search did not identify a stable unobstructed acoustic window.

\subsection{Standard Views and Labeled Data}
\label{sec:res_views}

\begin{figure*}[!t]
\centering
\includegraphics[width=0.86\textwidth]{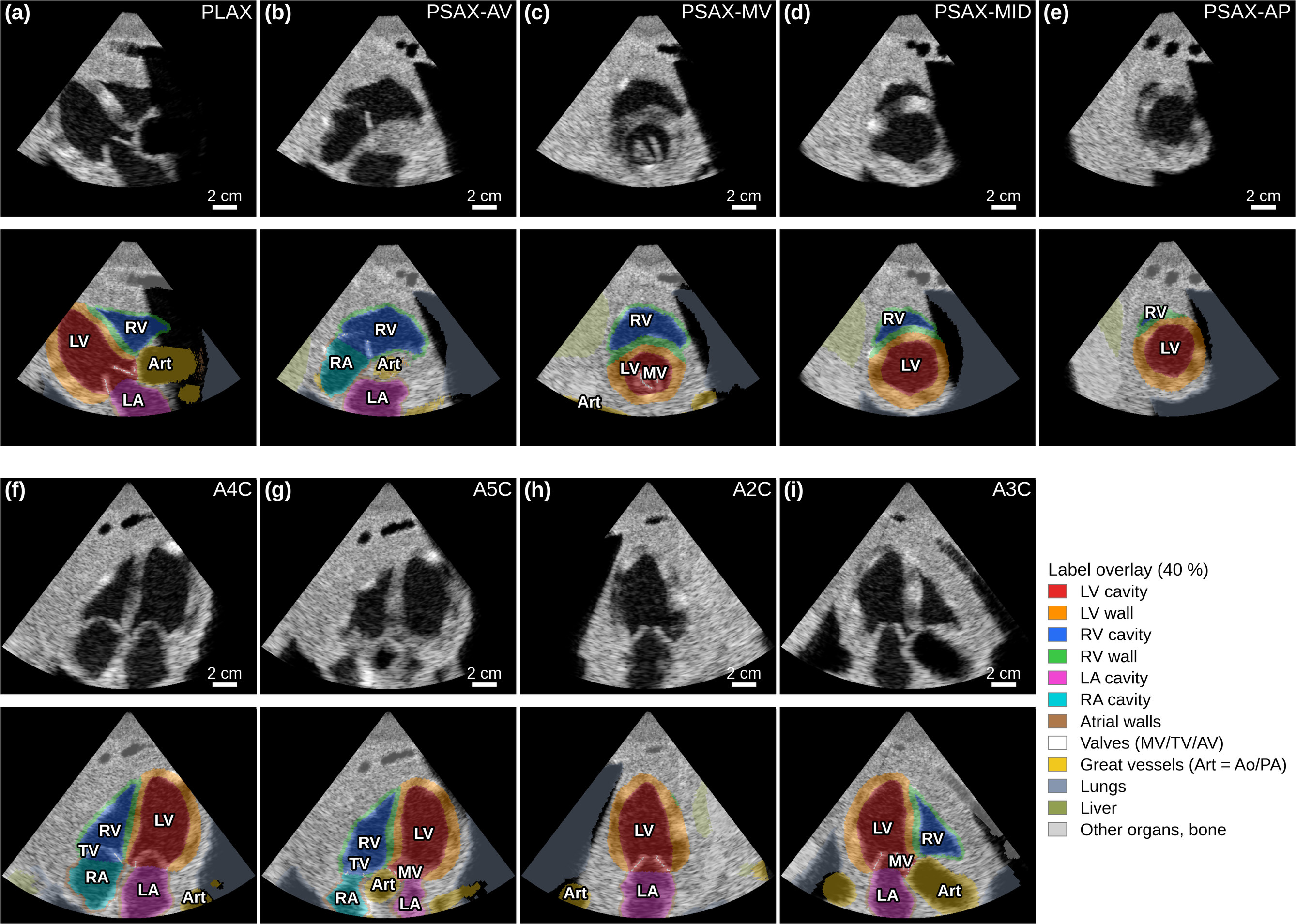}
\caption{Standard transthoracic views of one patient model at end-diastole, computed automatically from valve and apex landmarks with the contact point constrained to the corresponding acoustic window (ASE orientation, default parameters). (a)~PLAX. (b)--(e)~PSAX at the aortic-valve, mitral-valve, mid-ventricular, and apical levels. (f)--(i)~A4C, A5C, A2C, and A3C. Each B-mode image (top) is shown with its label overlay (bottom, where Art is the aorta or pulmonary artery). Depth is 15~cm for the parasternal and 17~cm for the apical views, and scale bars are 2~cm. Papillary muscles are not modeled. Straight black boundaries mark the limit of the scatterer region (bounding box of the heart enlarged by 45~mm) or tissue behind lung.}
\label{fig:views}
\end{figure*}

Figure~\ref{fig:views} shows the nine standard views computed automatically for one model. To test the method beyond this example, we audited the reference poses in the 64 library models. Counting undefined poses as failures, the label-map checks were passed in 85.9--100\% of the models, from 55 of 64 in the PSAX view at the mitral level to 64 of 64 in the A4C view (Supplementary Table~S6). A pose could not be defined for at most two models per view. Among the 63 models with a defined mitral-level PSAX pose, 55 passed (87.3\%). Most failures were caused by a neighboring chamber entering the plane (PLAX and A2C) or by a non-circular LV or aortic-root cross-section (PSAX). The median inclination of the LV axis in the PLAX view was 46$^\circ$ relative to the horizontal axis of the image. This orientation may partly reflect the supine acquisition geometry of the source CT studies.

\begin{figure}[!t]
\centering
\includegraphics[width=\columnwidth,height=0.85\textheight,keepaspectratio]{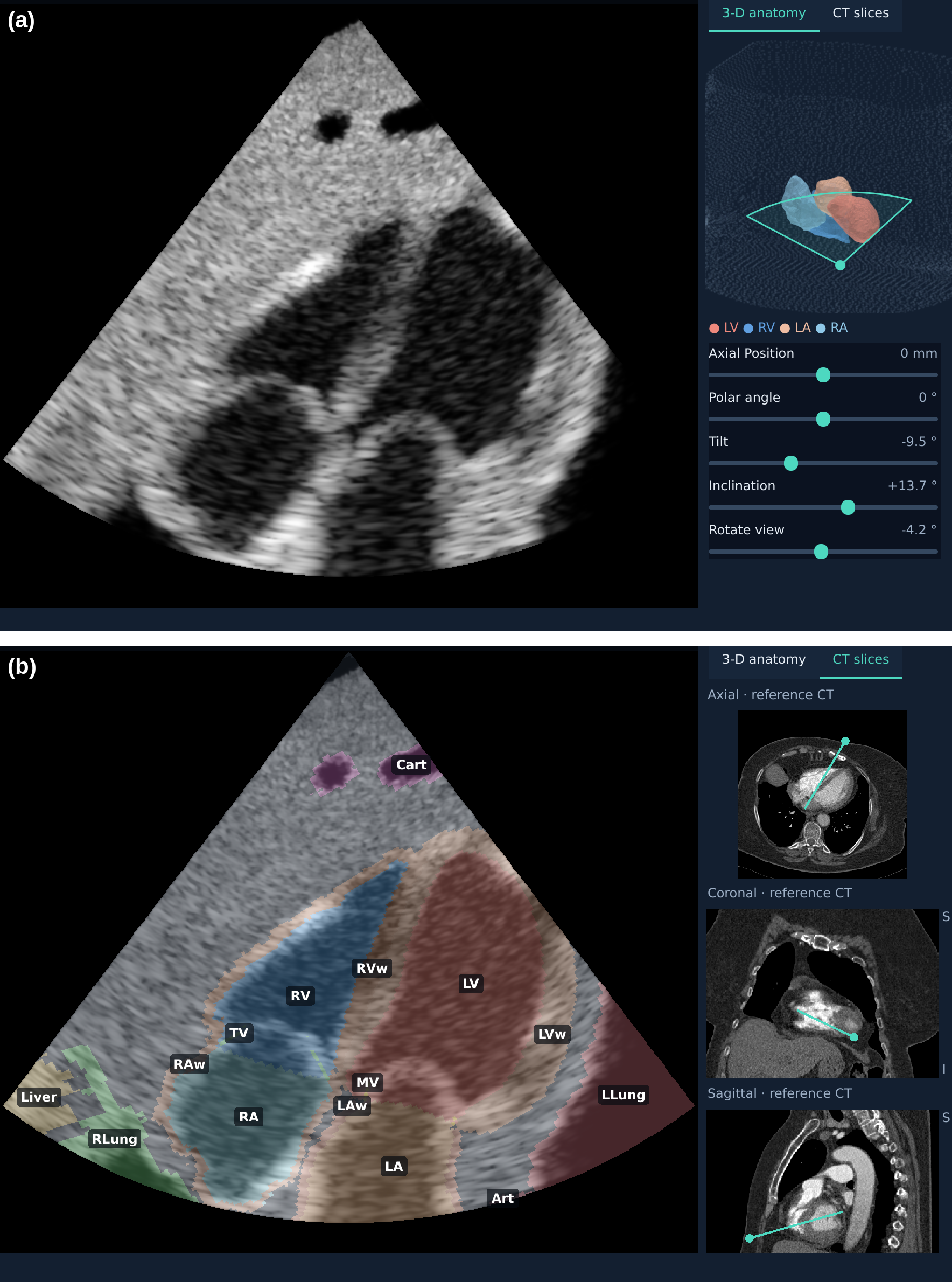}
\caption{Interactive ARUS application (crops of the application window, pixel size of 0.308~mm). (a)~Live four-chamber reference view: every frame is formed for the current probe pose, set with controls relative to the skin surface, and a 3D navigator shows the imaging plane. (b)~The same view frozen, with anatomical labels (w: wall, MV and TV: mitral and tricuspid valves, Art: artery, Cart: cartilage) and the CT slices showing the beam. Label colors differ among Figures~\ref{fig:anatomy}, \ref{fig:views}, and~\ref{fig:gui}.}
\label{fig:gui}
\end{figure}

Figure~\ref{fig:gui} shows the application during a simulated examination. The user moves the probe over the chest, loses and recovers the acoustic window, overlays the anatomical labels, and returns to a reference view. Because the production mode exports images with their known probe poses and, optionally, the anatomical label maps corresponding to the same imaging plane and cardiac phase, it can sample poses around the standard views of all 64 models to build training sets for view recognition and probe guidance.

\subsection{Computational Performance}
\label{sec:res_performance}

Table~\ref{tab:performance} reports the frame rate for two patient models at the default depth (160~mm) and sector (74.6$^\circ$), with a new probe pose and a stored keyframe in every frame. Homogeneous propagation ran at 79.2--83.9 frames/s. The CT path loss added about 4.5~ms per frame and the cortical echoes about 5~ms, giving 45.2--46.8 frames/s for the complete default configuration, with 95th-percentile frame times of 23.2 and 22.8~ms (Supplementary Table~S7). During live scanning, each frame is formed from the stored keyframe nearest to the current cardiac time, without temporal interpolation, so the cardiac motion advances in 80-ms steps (12.5 updates per second). The CT texture introduces no additional run-time computation, as its modulation factors are incorporated into the scatterer amplitudes offline.

In the homogeneous benchmark, distributing each scatterer across a warp reduced the coherent summation from 67.2 to 8.5~ms per frame, a 7.9-fold acceleration, with relative differences in the IQ data below $3\times10^{-6}$. The simulation reserved 3.07~GiB of GPU memory. On the shared RTX 3090, the default configuration ran at about 18 frames/s. In production mode, the RTX 5090 exported up to 18.9 pairs of end-diastolic and end-systolic images per second at random poses, including the label maps and storage. Loading a model takes 35--55~s and is excluded from these figures.

\begin{table}[!t]
\caption{Frame rate on the NVIDIA RTX 5090.\label{tab:performance}}
\centering
\footnotesize
\begin{tabularx}{\columnwidth}{>{\raggedright\arraybackslash}Xcc}
\toprule
\textbf{Configuration} & \textbf{CAD-PE 002} & \textbf{CAD-PE 005}\\
\midrule
Homogeneous propagation (frames/s) & 79.2 & 83.9\\
+ CT path loss (frames/s) & 58.2 & 61.6\\
+ cortical echoes (frames/s) & 45.2 & 46.9\\
+ CT texture, default (frames/s) & 45.2 & 46.8\\
Default 95th-percentile frame time (ms) & 23.2 & 22.8\\
\bottomrule
\end{tabularx}
\vspace{2pt}
\parbox{\columnwidth}{\footnotesize Each configuration was measured in two separate runs of 150 frames (five 3D probe trajectories of ten consecutive keyframes, each rendered three times within the run). Values are means of the two runs. Timing includes point transformation and selection, propagation, coherent summation, B-mode processing, and transfer of the image to the host.}
\end{table}

\section{Discussion}
\label{sec:discussion}

\subsection{Findings and Scope}

The cyst phantom showed why we retained the PSF sidelobes. With only a Gaussian main lobe, the simulated cyst was 33.0~dB darker relative to the background than in SIMUS. Including the sidelobes reduced the difference to 2.4~dB. Applying the attenuation only at the center frequency overestimated the echo loss of a point target at 140~mm by 7.0~dB. The rib experiment tested a different part of the model. CT-based attenuation placed the shadow behind the rib at the displaced probe position (Figure~\ref{fig:window}), an effect that a global gain adjustment or a depth-dependent TGC cannot reproduce.

ARUS preserved the depth dependence of the myocardial signal more closely than the individual speckle pattern. Across six views, the depth-profile error was 0.68~dB and the myocardial envelope correlation was 0.66. Both calculations used SIMUS as the reference for a bank derived from SIMUS, so they are not an independent validation of the acoustic model. A test of speckle tracking would need to measure displacement errors over time.

Regularization reduced the myocardial volume change to 0.22--0.43\% in the four models examined in detail. Yet the model in Figure~\ref{fig:anatomy} had a simulated RV EF of 16\%. The volume constraint alone tells us little about the accuracy of RV function in that patient, and the motion is statistical, not measured in each patient. The view audit uses the same anatomical criteria that define the views. It also favors accessible anatomy, because cases without a stable window were excluded from the library. Datasets generated from the library may under-represent difficult anatomies.

One use of the exported poses would be to train a guidance algorithm on controlled offsets from the apical four-chamber view. Its performance could then be measured on held-out clinical acquisitions with independently recorded probe poses. ARUS may also help teach how the thorax limits the acoustic window.

\subsection{Relation to Existing Simulators}

ARUS belongs to the hybrid family that combines PSF-weighted scatterers with ray-based propagation~\cite{SolanoCordero2025}. As in convolution simulators~\cite{Gao2009,Storve2017} and in the cardiac pipelines built on them~\cite{Alessandrini2015,Burman2024}, the system response is applied in the image domain, and, as in~\cite{Storve2015,Storve2017}, the scatterer trajectories are kept in GPU memory. The closest system is that of Amadou et al.~\cite{Amadou2024}, which also places scatterers in CT-derived thoraces, supports arbitrary probe poses, and locates standard views from anatomical landmarks. Its Monte Carlo path tracing explicitly models reflected and refracted acoustic paths, whereas ARUS uses straight-path attenuation and transmission factors supplemented by a phenomenological model of cortical bone echoes. The evaluation by Amadou et al.\ included phantom experiments and the assessment of synthetic training data for view classification on clinical images. ARUS adds a dynamically deforming heart with reconstructed walls and valves, persistent tissue scatterers, and a depth-dependent broadband complex PSF bank. The reported timings were obtained on different hardware and under different simulation conditions and cannot be compared directly.

\subsection{Limitations and Future Work}

\textit{Image formation:} ARUS outputs image-domain IQ data and no element-level RF signals, which limits its use for the development and evaluation of channel-domain beamforming algorithms. The image-formation model is linear and restricted to fundamental-frequency imaging: harmonic and Doppler imaging are not modeled, and blood scatterers are included only to emulate temporal speckle decorrelation. The PSF bank is specific to one probe and center frequency, rotates the on-axis response, and approximates the elevation response, and it has been verified only against SIMUS.

\textit{Propagation:} Bone and lung are modeled with straight paths, normal-incidence transmission, and attenuation at the center frequency, without refraction, reverberation, or lung artifacts. Because the excess attenuation of bone and lung is applied at the center frequency, an approximation that overestimated the loss in soft tissue by 7.0~dB at 140~mm (Section~\ref{sec:res_simus}), the darkness of the simulated shadows is likely overestimated. Soft tissues share a single sound speed and attenuation, cortical echo amplitudes are phenomenological, specular echoes from valves and endocardium are not modeled, and the relative echogenicities (Supplementary Table~S1) include ad hoc values that should be replaced by measured reference values as these become available.

\textit{Anatomy and motion:} Scatterers fill only the bounding box of the heart enlarged by 45~mm, which, together with the CT field of view, precludes subcostal and suprasternal views. Papillary muscles and trabeculae are absent. The motion is statistical and sampled with 12 keyframes, and the CT phase is assigned to end-diastole by convention, which may affect the modeled cavity volumes, wall thickness, and resulting functional parameters. All models come from a single cohort of patients with pulmonary embolism imaged in the supine position, in whom the RV may be abnormal. Probe pressure, full respiratory motion, and realistic freehand trajectories are incompletely represented, and the application uses sliders instead of a tracked probe. Finally, the simulated images were not compared with clinical recordings. Appearance and display parameters were selected using CAMUS training images, and the optional temporal acquisition effects were adjusted using EchoNet-Dynamic recordings, so such a comparison requires held-out data.

Planned work includes independent acoustic validation against another simulator or a physical phantom, blinded assessment of the automatically selected views by echocardiographers, and comparison of image statistics at matched depths with held-out clinical recordings. We also plan to extend the PSF banks to other probes and frequencies, to model specular interfaces, blood flow~\cite{Ekroll2023}, refraction, and reverberation, and to broaden anatomical diversity with other CT cohorts and libraries of heart shapes~\cite{Rodero2021,Strocchi2020}.

\section{Conclusions}
\label{sec:conclusions}

ARUS renders a beating heart in a CT-derived thorax as the user moves a virtual probe. In the rib experiment, moving the probe behind a rib put part of the heart in shadow. With path loss and cortical echoes enabled, the default renderer exceeded 45 frames/s on an NVIDIA RTX 5090 in both benchmark models. The ability to revisit a view with a known probe pose makes it possible to measure navigation errors in simulation. Whether that practice helps an operator recover the same view in a patient remains an open question.

\vspace{6pt}

\supplementary{\ARUSsupplementarylead{} Section~S1 (synthesis of the focused PSF bank), Table~S1 (acoustic properties and relative echogenicity of the tissue classes), Table~S2 (correspondence between the TotalSegmentator and XCAT classes), Table~S3 (SIMUS settings of the reference PSF bank), Table~S4 (definition of the standard views and of the automatic checks), Table~S5 (yield of the model construction), Table~S6 (audit of the automatic standard views), and Table~S7 (frame times).}

\authorcontributions{Conceptualization, J.L.H. and C.M.S.-C. Methodology, J.L.H. and C.M.S.-C. Software, J.L.H. Validation, C.M.S.-C., P.M.-M. and J.L.H. Formal analysis, C.M.S.-C. Investigation, M.P.-L., R.J.P.-Y. and J.M.U. Resources, C.M.S.-C. and P.M.-M. Data curation, N.E.-B., F.A.-V., S.G.-D., J.G.M. and A.A.-C. Writing of the original draft, C.M.S.-C., N.E.-B., M.P.-L. and J.L.H. Review and editing, all authors. Visualization, C.M.S.-C. Supervision, J.L.H. Project administration, J.M.U. and J.L.H. Funding acquisition, J.L.H. All authors have read and agreed to the published version of the manuscript.}

\funding{This work has been partially funded by the Spanish Ministry of Economic Affairs and Digital Transformation (Ministerio de Asuntos Econ\'omicos y Transformaci\'on Digital, Gobierno de Espa\~na), Project MIA.2021.M02.0005 TARTAGLIA, from the Recovery, Resilience, and Transformation Plan financed by the European Union through Next Generation EU funds. TARTAGLIA takes place under the R\&D Missions in Artificial Intelligence program, which is part of the Spain Digital 2025 Agenda and the Spanish National Artificial Intelligence Strategy.}

\institutionalreview{Not applicable. This study used only publicly available, de-identified datasets: the CAD-PE challenge data~\cite{Gonzalez2020}, CAMUS~\cite{Leclerc2019}, and EchoNet-Dynamic~\cite{Ouyang2020}. These data were collected and anonymized by their original providers under the ethical approvals described in the corresponding publications, and they were used here in accordance with their data-use terms.}

\informedconsent{Patient consent was waived because only publicly available, anonymized data were used.}

\dataavailability{The PSF banks and the simulated data are available from the corresponding author on reasonable request. The CAD-PE~\cite{GonzalezDataPort2019}, CAMUS~\cite{Leclerc2019}, EchoNet-Dynamic~\cite{Ouyang2020}, and CONRAD~\cite{Unberath2015} datasets and the 3D Slicer CTCardioMultiVolume sample data~\cite{Fedorov2012} are available from their original providers.}

\acknowledgments{The authors thank the partners of the TARTAGLIA consortium and the providers of the public CAD-PE, CAMUS, EchoNet-Dynamic, and CONRAD datasets and of the 3D Slicer sample data. During the preparation of this study and manuscript, the authors used Claude (Anthropic, 2026 versions) for the purposes of assisting with the development of the GUI and of the scripts for data analysis and figure generation, and with the drafting and revision of the text. The authors have reviewed and edited the output and take full responsibility for the content of this publication.}

\conflictsofinterest{The authors declare no conflicts of interest.}

\abbreviations{Abbreviations}{
The following abbreviations are used in this manuscript:\\

\noindent
\begin{tabular}{@{}ll}
4D & Four-dimensional (three spatial dimensions and time)\\
A2C, A3C, A4C, A5C & Apical two-, three-, four-, and five-chamber view\\
AI & Artificial intelligence\\
ASE & American Society of Echocardiography\\
CPU & Central processing unit\\
CT & Computed tomography\\
DAS & Delay and sum\\
ECG & Electrocardiogram\\
ED, ES & End-diastole, end-systole\\
EF & Ejection fraction\\
FWHM & Full width at half maximum\\
GPU & Graphics processing unit\\
GUI & Graphical user interface\\
HU & Hounsfield units\\
IQ & In-phase and quadrature (complex baseband) signal\\
LA, LV, RA, RV & Left atrium, left ventricle, right atrium, right ventricle\\
PLAX & Parasternal long-axis view\\
PSAX & Parasternal short-axis view\\
PSF & Point-spread function\\
RF & Radio frequency\\
RMS & Root mean square\\
TGC & Time-gain compensation
\end{tabular}
}

\bibliographystyle{unsrtnat}
\bibliography{references}

\end{document}